\documentclass[twocolumn,amsmath]{aastex702}

\usepackage[T1]{fontenc}
\usepackage{graphicx,xspace,xcolor}

\newcommand{\kepler}{\textit{Kepler}\xspace}
\newcommand{\tess}{\texttt{TESS}\xspace}
\newcommand{\gaia}{\texttt{Gaia}\xspace}

\shorttitle{Inner transiting planets and outer astrometric giants}
\shortauthors{Mulders}

\begin{document}

\title{TESSting the relation between inner transiting planets and outer astrometric giants using Gaia DR4}

\author[orcid=0000-0002-1078-9493,gname=Gijs,sname=Mulders]{Gijs D. Mulders}
\affiliation{Instituto de Astrof\'isica, Pontificia Universidad Cat\'olica de Chile, Av. Vicu\~na Mackenna 4860, 7820436 Macul, Santiago, Chile}
\email[show]{gijs.mulders@uc.cl}
\correspondingauthor{Gijs D. Mulders}

\begin{abstract}
The correlation between inner small planets and outer giant planets provides a key constraint on models of planet formation and evolution, but its strength has been debated. Here, we investigate the correlation using two homogeneous datasets: transiting planets from TESS and astrometric planets from Gaia DR4, compared with matched control stars. We find that TESS objects of interest are twice as likely ($2.1^{+0.6}_{-0.6}$, $2.4\sigma$) to host outer giant planets as the control sample. Vice versa, Gaia astrometric giant planet candidates are twice as likely to host a TOI as the control ($2.2^{+0.5}_{-0.5}$, $3.0\sigma$). These correlations persist for the more reliable candidates, and show no significant dependence on stellar metallicity or stellar mass. 
The enhancement around brown-dwarf companions ($3.0^{+3.1}_{-1.6}$) is consistent with that around planetary mass companions (ratio $1.0^{+0.9}_{-0.5}$), but is not detected around stellar-mass companions.
The distributions of inner planet size and period and of outer companion mass, period, semi-major axis, and eccentricity do not differ significantly from the controls, and inner and outer planets are uncorrelated in size, period and mass--period slope, consistent with a random pairing. The only, tentative, exception is a lack of giants ($R\geq6\,R_\oplus$) with short ($<$8\,d) orbital periods around astrometric exoplanet hosts.
An elegant interpretation of these results is that the formation of inner and outer planets is not connected, as if they were drawn independently from their respective occurrence rate distributions, with the apparent correlation arising because $53^{+10}_{-13}\%$ of stars do not form any detectable planets.
\end{abstract}


\section{Introduction} \label{sec:intro}
Super-Earths or sub-Neptunes, for lack of a better terminology, are some of the most frequently occurring planets found in the galaxy. Characterized by relatively short orbital periods (${\sim}1{-}100$ days) and modest sizes (${\sim}1{-}4\, R_\oplus$) they have no direct analogue in the solar system. Yet, they orbit about a third to a half of sun-like stars \citep{2018ApJ...860..101Z,2018AJ....156...24M,2019MNRAS.490.4575H}. Giant planets, on the other hand, orbit roughly a quarter of stars and are mostly located in $1-10$ au range \citep{2019ApJ...874...81F,2021ApJS..255...14F}. Jupiter analogues are not uncommon, with an estimated occurrence of ${\sim} 7\%$ \citep{2020MNRAS.492..377W}.

The hotter super-Earths and colder giant planets are often found in the same systems \citep{2018AJ....156...92Z,2019AJ....157...52B} with an estimated $40\%$ of super-Earths also having a giant planet in the system, and vice versa \citep{2022ApJS..262....1R}. However, due to the small sample sizes, and the need to combine different exoplanet surveys and detection methods, there exists a large uncertainty on the strength of this correlation \citep{2024ApJ...968L..25B,2025AJ....169..235V}, sometimes resulting in non-detections \citep[e.g.][]{2023A&A...677A..33B}. On top of that, the correlation may depend on planet properties such as size \citep{2025ApJ...988..101L}, semi-major-axis \citep{2022ApJS..262....1R}, eccentricity \citep{2025ApJ...982L...7B}, or metallicity \citep{2024ApJ...968L..25B}.

\begin{figure*}
\centering
\includegraphics[width=\textwidth]{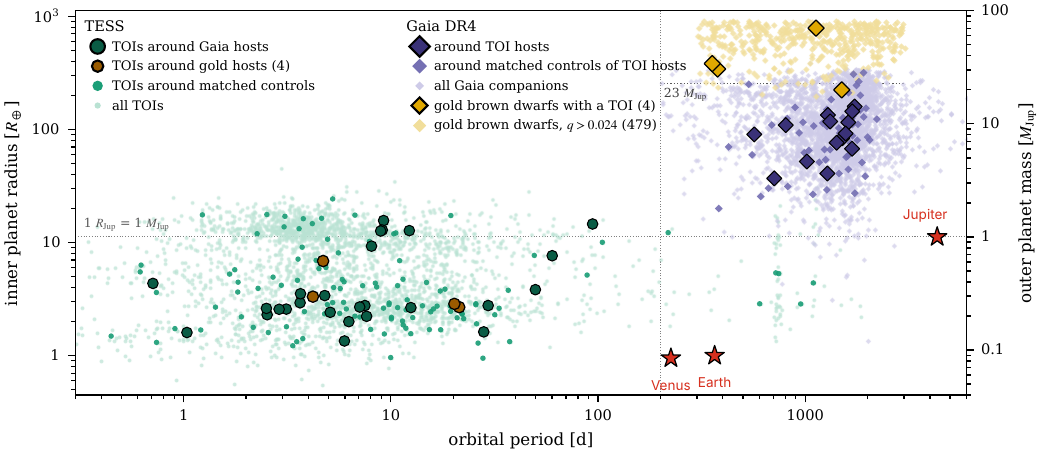}
\caption{Inner transiting planets and outer astrometric companions in the two catalogues. \tess Objects of Interest (TOIs, left axis, green circles) are shown in planet radius and orbital period. \gaia DR4 astrometric companions (right axis, purple diamonds) in mass and orbital period. The vertical axes are aligned so that 1\,$M_{\rm Jup}$ and 1\,$R_{\rm Jup}$ are at the same height, and a factor of 10 spans the same height in both. Light symbols show the full samples, dark symbols the cross-matched systems, and medium symbols the planets around the matched controls. Light gold diamonds show the brown dwarfs of the \gaia gold sample that lie above the mass-ratio cut of the main sample ($q>0.024$, i.e.\ 23\,$M_{\rm Jup}$ for a 0.91\,$M_\odot$ host; horizontal dotted line), dark gold diamonds those with a TOI, and bronze circles the TOIs of their hosts. The vertical dotted line marks 200\,d, the period limit used for the inner planets. The radii and periods of Venus, Earth and Jupiter are shown for reference. \label{fig:planes}}
\end{figure*}

Why some cold giant exoplanets are accompanied by hot super-Earths while others --- like Jupiter in the solar system --- are not, remains unclear. In principle, a protoplanetary disk that has enough mass to form a giant planet outside the snow line could also form a super-Earth closer to the star \citep{2022ApJ...926...62C}. Subsequent migration of giant planets and their dynamical interactions with inner super-Earths would then weaken the observable relations \citep{2021A&A...656A..71S}. However, not all disks may have the favorable conditions to directly form super-Earths even if they can form giant planets \citep{2015Icar..258..418M,2023ApJ...952L..20C}. Forming giant planets may also prevent the formation of super-Earths in some systems, either by blocking the inward migration of super-Earths \citep{2015ApJ...800L..22I} or by throttling the inward radial drift of pebbles \citep{2019A&A...627A..83L,2021ApJ...920L...1M}. 

Two large surveys are currently underway that monitor the same stars for both types of exoplanets. The Transiting Exoplanet Survey Satellite, \tess, is performing an all sky survey of transiting exoplanets \citep{2015JATIS...1a4003R}. The \gaia\ mission \citep{2016A&A...595A...1G} has recently announced thousands of giant exoplanets through their host stars astrometric motion \citep{2026arXiv261215775G}. A first comparison of \gaia DR4 giant planet candidates with \tess\ small planet candidates around K dwarfs finds an excess of \gaia giants in systems with small inner planets \citep{2026arXiv261215481L}. Conversely, close-in \tess\ planet candidates are about three times as common around \gaia hosts as around matched stars \citep{2026arXiv261227197C}. The combined catalogue is expected to contain ${\sim}200$ systems with both a transiting planet and a cold Jupiter \citep{2023AJ....166..231E}. 

Unlike earlier studies that often combined different surveys and detection methods, these two surveys provide homogeneous samples with well-defined selection criteria, which allows matched control samples to be constructed in both directions. The \gaia\ DR4 exoplanet candidate catalogue \citep{2026arXiv261215775G}, based on the orbit determinations of \citet{2026arXiv261202820S}, lists astrometric companions with masses up to 30\,$M_{\rm Jup}$, typically super-Jupiters at about 1--4 au. The gold sample extends this population into the brown-dwarf regime \citep{2026arXiv261206171G}, allowing to test whether the correlation also holds for companions that did not form through core accretion.

In this work, we crossmatch the \tess\ Objects of Interest (TOIs) with the \gaia\ DR4 astrometric planet candidates (Figure~\ref{fig:planes}). We compare the rate of \gaia\ candidates among TOI host stars with that among control stars matched in magnitude, absolute magnitude, colour, and number of \tess\ sectors to measure the strength of the correlation between outer and inner planets. Conversely, we compare the rate of TOIs among \gaia\ candidate hosts with that among matched controls, to measure the strength of the correlation in the other direction. We then test whether any difference depends on the stellar properties, as well as on the properties of the planets in either sample, such as size and orbital period. We also test for confounding factors that may influence the observed strength of the correlation such as the reliability of planet candidates in both samples.
We compare our results to those in the literature, and discuss whether the strength and shape of the correlation point to a physical connection between formation of planets at different distances to the star, or to a shared underlying factor in their formation.

\section{Data and methods} \label{sec:methods}

\subsection{Samples} \label{sec:samples}

The \tess\ sample consists of the \tess Objects of Interest (TOIs, \citealt{2021ApJS..254...39G}) in the ExoFOP catalogue with planet-like dispositions: confirmed (CP) and known planets (KP), planet candidates (PC) and ambiguous planet candidates (APC). TOIs without a disposition are counted as a PC, while TOIs with a disposition or false positives or false alarms are excluded. 
The list, downloaded from ExoFOP on 2026 December 7, contains 6755 planet-like TOIs around 6434 stars.

The \gaia\ sample consists of the DR4 catalogue of exoplanet candidates \citep{2026arXiv261215775G}, which is based on the astrometric orbit solutions of \citet{2026arXiv261202820S}. We keep the candidates detected through astrometry alone, and remove solutions flagged as spectroscopic or eclipsing binaries as well as candidates that are also listed as radial-velocity or transit candidates. To select outer giant planets and to remove stellar companions, we further require an orbital period $P\geq200$\,d and a mass ratio $q=M_2/M_1<0.024$ following \citet{2026arXiv261206171G} (about 25\,$M_{\rm Jup}$ for a solar mass star).
The gold sample of \citet{2026arXiv261206171G} is a stricter subset of high-quality orbital solutions, with fewer planets but in which companion masses extend into the brown-dwarf and stellar regime. For the gold sample we do not apply the mass-ratio cut, so that planet-mass ($M\leq13\,M_{\rm Jup}$), brown-dwarf ($13$--$80\,M_{\rm Jup}$) and stellar-mass companions can be compared.
The reliability of the astrometric planets is defined as follows: Candidates with an exoplanet probability $P_{\rm exo}>0.5$ in the classifier of the catalogue are called reliable, the others less reliable. 

\begin{deluxetable}{ll}
\tabletypesize{\footnotesize}
\tablecaption{Settings of the matched-control design. \label{tab:design}}
\tablehead{\colhead{Setting} & \colhead{Value}}
\startdata
Pool & $1.5\times10^5$ random DR4 stars \\
Cuts & $4<G<13.5$, $\varpi>2$\,mas, $\geq1$ sector \\
Matched on & $G$, $M_G$, $G_{\rm BP}-G_{\rm RP}$ \\
Exact match & sectors: 1, 2, 3--4, 5--8, 9--13, $\geq14$ \\
Controls per host & $k=10$, no replacement \\
Caliper & 1 (standardized) \\
\enddata
\end{deluxetable}

\subsection{Crossmatching} \label{sec:xmatch}

We link TOI hosts to \gaia\ DR4 through their \gaia DR3 identifier. The TIC identifier is matched to a \gaia DR3 source with the ExoFOP TIC--\gaia\ crossmatch table \citep[version of 2026 March 6;][]{2026RNAAS..10...77H}. For stars that are not in this table, we use the \gaia DR2 identifier listed in the TIC and the DR2--DR3 neighbourhood table. The DR3 source is then matched to DR4 with the DR3--DR4 neighbourhood table, taking the best neighbour flagged as a probable match and, among those, the one with the smallest angular separation. In the opposite direction, the DR4 candidate hosts are linked to the TIC through DR3 with the same two routes, and by a positional match using the proper motions as a third route. The routes are compared, and cases where they disagree are flagged. In these cases the ExoFOP table takes priority over the DR2 route, and the DR2 route over the positional route.

Of the 6434 stars with a planet-like TOI, 6317 are linked to a DR4 source, and 5950 (92\%) also pass a position check, in which the TIC position, propagated with its proper motion, lies within 2\,arcsec of the DR4 position. Only these stars are used as TOI hosts. The routes give conflicting identifications for 167 of the 6317 stars, of which 156 pass the check. In the opposite direction, 5471 of the 5473 candidate hosts are linked to a TIC star, with conflicting identifications for 9 of them (and 25 for which the position route disagrees with the identifier routes).

Among the 5473 \gaia\ candidate host stars, 28 also host a planet-like TOI, with 34 TOIs in total. Of the 27 companions with a mass estimate, 23 are below and 4 above 13\,$M_{\rm Jup}$ (Figure~\ref{fig:planes}). The gold sample adds three systems with a TOI and a brown dwarf of 30--70\,$M_{\rm Jup}$.

\begin{figure*}
\centering
\includegraphics[width=\textwidth]{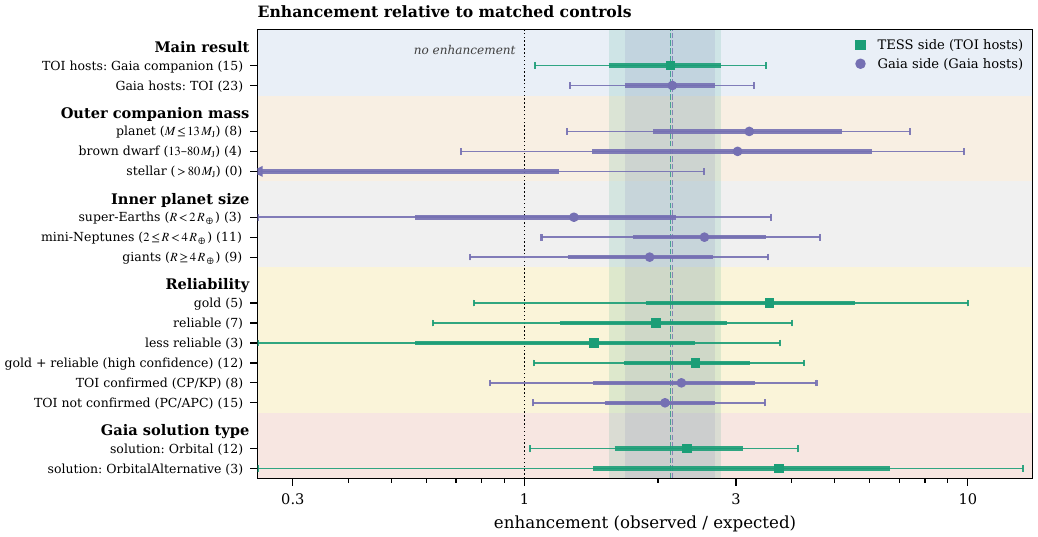}
\caption{Enhancement factor of outer giants around TOI hosts (\tess side) and of TOIs around \gaia hosts (\gaia side). It is measured as the observed number of planets divided by the number expected from the matched controls. Thick and thin bars are the 68\% and 95\% intervals while an arrow indicates an upper limit. The dashed lines and bands are the values quoted in the abstract for reference. Rows are grouped by background colour: the two directions of the test; the \gaia gold sample split by companion mass (boundaries at 13 and 80\,$M_{\rm Jup}$); the TOIs of \gaia hosts split by radius; reliability (\gaia candidate quality for the \tess side, TOI disposition for the \gaia side); and the \gaia solution type (\tess side). The number of planets is listed in parentheses. \label{fig:enhancement}}
\end{figure*}

\subsection{Matched control samples} \label{sec:controls}

The next step is to determine whether systems with both inner and outer planets occur more frequently than expected based on random chance. We construct control samples of stars without detected inner planets but with similar statistical properties, and measure the incidence of outer planets in these control samples. We repeat this procedure for the outer planets. The control samples are also indicated in Figure~\ref{fig:planes} for a visual comparison.

The criteria for drawing the control samples are listed in Table~\ref{tab:design}. The goal for drawing the control sample is to have as many stars that are as similar to the target sample as possible, and is thus always a trade-off between sample size and closeness of the match. Matching on stellar magnitude and color controls for the distance and mass/radius of hosts that directly affect planet detectability, while the match on \tess sectors avoids bias towards small planet detections in and towards the \tess continuous viewing zones.

The controls are drawn from a random pool of $1.5\times10^5$ \gaia\ DR4 stars, minus the hosts, with the settings in Table~\ref{tab:design}. Stars with only false-positive TOIs stay in the pool as stars without a planet. The parallax is controlled indirectly through $G$ and $M_G$, but is used with the stellar mass and radius as a balance check. After matching, the standardized mean differences between hosts and controls are below 0.12 for all stellar properties. The planet hosts are about 0.1\,dex more metal-rich than these controls, indicating a possible metallicity dependence. When we repeat the matching with \gaia\ [M/H] as an extra control variable (for the 2048 TOI hosts and 3174 \gaia\ hosts that have a measured metallicity), this difference is removed but the enhancement (Sect.~\ref{sec:estimator}) changes by less than 0.1 on both sides (Sect.~\ref{sec:res_mh}).

\subsection{Enhancement estimator} \label{sec:estimator}
We define the enhancement factor of inner (or outer) companions by dividing the number of detections by the expected number in their controls. We perform a bootstrap over the multiple matched sets to derive 1$\sigma$ and 2$\sigma$ confidence intervals through their 68\% and 95\% percentiles. We also calculate the two-sided probability $p$ of observing a number of positive hosts at least as extreme as observed for an enhancement of 1 (no correlation) from the Poisson-binomial distribution within the matched sets. The resulting enhancement factors and probabilities are given in Sect.~\ref{sec:res_main}.

To test what drives the enhancement, we repeat the measurement for subsamples while keeping the matched sets (Fig.~\ref{fig:enhancement}): by \gaia\ candidate quality, solution type and companion mass, by TOI disposition and planet radius, and by stellar mass and metallicity (Sect.~\ref{sec:res_mh}).

In most of these tests, the enhancement factor remains consistent with the full sample measurement, though with a larger confidence interval that can be consistent with no or significantly stronger enhancements. The only exception are stellar companions more massive than brown dwarfs, where the non-detection of inner companions is not consistent with an enhancement (Sect.~\ref{sec:res_main}). 

We also verified that varying the number of controls ($k=5$--20), the caliper (0.3 to none), the matching variables (adding stellar mass, radius, or parallax) and the random seed keeps the enhancement within 1.7--2.5 on the \tess\ side ($p=0.004$--0.11) and 1.9--2.5 on the \gaia\ side ($p\leq0.017$), where the seed alone changes it by less than 0.1.

\section{Results} \label{sec:results}

\begin{figure*}
\centering
\includegraphics[width=\textwidth]{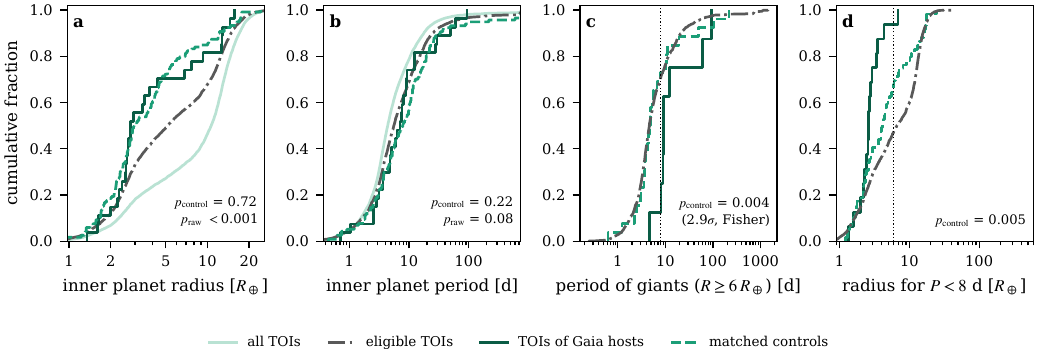}
\caption{Distribution of inner planet properties compared to the controls. Panels a and b: cumulative distributions of the planet radius and orbital period of the full sample (light green), the eligible sample (dark grey, dash-dotted; the TOIs whose host could enter the cross-match), the TOIs of \gaia\ hosts (dark green) and the TOIs of the matched controls (medium green, dashed). The numbers give the KS $p$ values of the TOIs of \gaia\ hosts against the matched controls ($p_{\rm control}$) and against the full sample ($p_{\rm raw}$). Panel c: orbital periods of the inner giant planets ($R\geq6\,R_\oplus$). Panel d: radius distribution of all planets with $P<8$\,d ($N=16$ for \gaia\ hosts, 59 for the controls). \label{fig:toi}}
\end{figure*}

\begin{figure*}
\centering
\includegraphics[width=\textwidth]{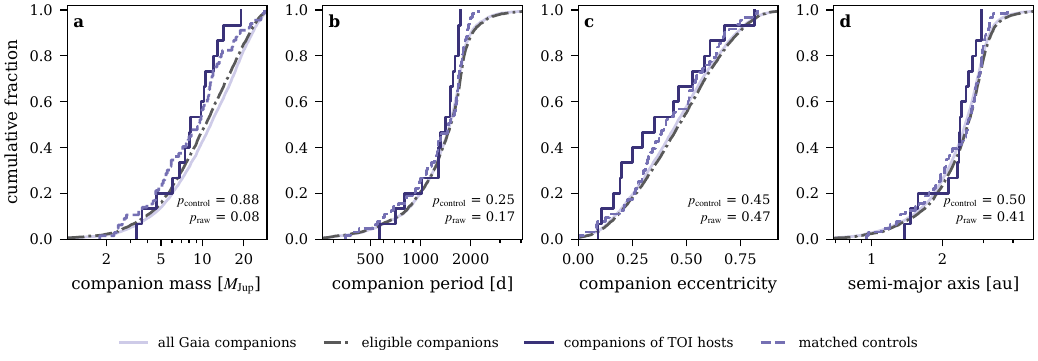}
\caption{Distribution of outer companion properties. Cumulative distributions of the companion mass, orbital period, eccentricity and semi-major axis of all companions (light purple), the eligible companions (dark grey, dash-dotted; those that could enter the cross-match), the companions of TOI hosts (dark purple) and the companions of the matched controls (medium purple, dashed). The numbers give the KS $p$ values against the matched controls ($p_{\rm control}$) and against the full sample ($p_{\rm raw}$). No significant differences between inner planet hosts and the control sample are detected. \label{fig:gaia}}
\end{figure*}

\subsection{Detected enhancement in both directions} \label{sec:res_main}
Outer astrometric giants are $2.13^{+0.64}_{-0.59}$ times more common around TOI hosts than around matched stars ($p=0.018$, $2.4\sigma$), and transiting planets are $2.15^{+0.54}_{-0.47}$ times more common around \gaia\ hosts ($p=0.003$, $3.0\sigma$; Fig.~\ref{fig:enhancement}). These values are consistent with the enhancement found from radial velocities \citep[$\approx2$--3;][]{2018AJ....156...92Z,2019AJ....157...52B,2022ApJS..262....1R} and with the earlier \tess--\gaia\ comparisons of \citet[$2.7^{+1.4}_{-1.0}$ for K dwarfs]{2026arXiv261215481L} and \citet[$3.1^{+1.2}_{-0.9}$ for planets of 2--20\,$R_\oplus$]{2026arXiv261227197C}.

The enhancement does not weaken for the more massive companions. In the gold sample that also includes astrometric stellar companions, 4 of the 557 hosts with a brown-dwarf companion ($13$--$80\,M_{\rm Jup}$) have a TOI, an enhancement of $3.0^{+3.1}_{-1.6}$ ($p=0.065$). For comparison, 8 of the 529 hosts with a planetary mass companion ($\leq13\,M_{\rm Jup}$) in the gold sample have a TOI, a similar enhancement of $3.2^{+2.0}_{-1.3}$. The two rates are statistically indistinguishable (ratio $1.0^{+0.9}_{-0.5}$). Only the stellar-mass companions ($>80\,M_{\rm Jup}$) show no enhancement: none of the 519 hosts has a TOI, against 3.5 expected at the enhancement of the planets (one-sided probability $p=0.03$) and 1.6 for no enhancement (two-sided probability of $p=0.39$), corresponding to an enhancement below 1.2 at 68\% and below 2.5 at 95\% confidence.

The enhancement of the \gaia hosts is also present for transiting planet candidates of different sizes: $2.5^{+0.9}_{-0.8}$ for mini-Neptunes ($2$--$4\,R_\oplus$ based on 11 systems) and $1.9^{+0.8}_{-0.7}$ for giant planets ($\geq4\,R_\oplus$) based on 9 events. For super-Earths ($<2\,R_\oplus$) it is lower, $1.3^{+0.9}_{-0.7}$, but this relies on 3 planets and is consistent with the larger planet sizes (3 observed against 4.4 expected, Poisson probability $p\approx0.4$). We next test whether the distribution of planet properties depends on the presence of the companions.

\subsection{Distributions of planet properties} \label{sec:res_props}
When the properties of the cross-matched planets differ from those of the full sample, this can be a result of selection and detection biases. The clearest case is the radius distribution of the inner planets (Fig.~\ref{fig:toi}a): the TOIs of \gaia hosts are much smaller than all TOIs, with a median radius of 2.8 versus 10.7\,$R_\oplus$, and a minuscule probability that they are drawn from the same sample (KS $p_{\rm raw}=10^{-5}$). This difference disappears when they are compared with the radii of TOIs from the matched control samples ($p_{\rm control}=0.72$), so clearly a detection bias. We repeated the test for the other properties, showing the before ($p_{\rm raw}$) and after ($p_{\rm control}$) probabilities in Figs.~\ref{fig:toi} and \ref{fig:gaia}.
None of the property distributions of the cross-matched planets (inner planet period or radius, outer planet mass, period, eccentricity, or semi-major axis) is significantly different from the controls. It is somewhat surprising that the radius distribution of the TOIs is not different, given that they span a decade in radius from super-Earths to giant planets. On the other hand, only a few super-Earths are detected around these bright hosts (3 TOIs with $R<2\,R_\oplus$ around \gaia\ hosts), so the limited sensitivity of \tess\ to small planets may preclude detecting such a trend. 

One feature of the inner transiting planets stands out, however. Stars with astrometric giant planets lack short-period giants (Fig.~\ref{fig:toi}c). Only 1 of the 8 giants ($R\geq6\,R_\oplus$) around \gaia\ hosts has a period below 8\,d, against 19 of 26 around the matched controls (Fisher $p=0.004$, $2.9\sigma$). The period distribution of the giant planets (KS $p=0.013$) and the radius distribution of all planets with $P<8$\,d (median 2.6 versus $4.2\,R_\oplus$; KS $p=0.005$; Fig.~\ref{fig:toi}d) therefore also differ. The origin of this feature is unclear, and is in tension with the frequent presence of massive planetary or stellar companions at larger separations around hot Jupiters \citep{2014ApJ...785..126K,2015ApJ...800..138N}. 

A possible origin might lie in a different formation channel for this group of planets. Hot Jupiters are thought to form through high-eccentricity migration, whereas warm Jupiters and smaller planets can form by disk migration or in situ \citep{2018ARA&A..56..175D}. 
If high eccentricity migration disrupts planetary companions in the range probed by \gaia\ astrometry, this could explain the observed lack of outer giants. This would then place the transition from hot Jupiters to warm giants at 8\,d, towards the shorter end of the period valley that is typically placed at 10--100\,d \citep{2003A&A...407..369U,2010ApJ...722.1854W}, though coinciding with the dip in giant planet occurrence out to $\sim$10\,d \citep{2016A&A...587A..64S,2018ARA&A..56..175D}.

Differences in the eccentricity and semi-major axis distributions have previously been reported by \citet{2024ApJ...968L..25B,2025ApJ...982L...7B}. We do not see this in our data, although with only 15 companions the test is sensitive to large differences only. \citet{2022ApJS..262....1R} found that massive giants at short separations suppress inner small planets, but we find no shift of the companions of TOI hosts to lower masses ($p_{\rm control}=0.88$) or smaller orbits ($p_{\rm control}=0.50$) relative to the controls.

\subsection{Metallicity and stellar mass} \label{sec:res_mh}
\begin{figure}
\centering
\includegraphics[width=\columnwidth]{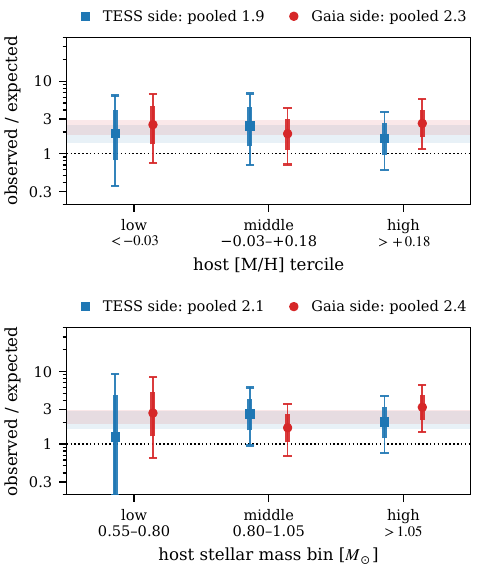}
\caption{Enhancement factor as function of stellar mass and metallicity. Terciles of the host \gaia\ [M/H] (top) and in three bins of stellar mass (bottom), with the bin boundaries below the labels. Thick and thin bars are the 68\% and 95\% intervals, and the shaded bands are the pooled values across the entire range. \label{fig:mh}}
\end{figure}
The TOI and \gaia hosts are about 0.1\,dex more metal-rich than the controls (Sect.~\ref{sec:controls}), but matching on [M/H] does not change the enhancement, indicating that the stellar metallicity does not drive the inner-outer planet correlation. To further investigate this, and other possible dependencies on host star properties previously derived in the literature, we also split the sample into three bins of \gaia\ metallicity and of stellar mass as in \citet{2025ApJ...982L...7B} (Figure~\ref{fig:mh}). Splitting the hosts in terciles of [M/H] gives enhancements of $1.9$, $2.4$ and $1.6$ for TOI hosts and $2.5$, $1.9$ and $2.6$ for \gaia\ hosts, with no significant variation ($p=0.82$ and 0.83), and a pooled value of $1.9^{+0.6}_{-0.5}$ and $2.3^{+0.6}_{-0.5}$. 
The same holds when dividing stellar mass in three equal bins of $0.55$--$0.8$, $0.8$--$1.05$ and $>1.05\,M_\odot$. We find enhancement factors of $1.2$, $2.6$, and $2.0$ for TOI hosts ($p=0.78$) and $2.7$, $1.7$, $3.2$ for \gaia\ hosts ($p=0.44$), showing no indication of a stellar dependence. 

However, a lack of observed variation is not a lack of intrinsic dependence. The confidence intervals do allow for a range of dependencies. The best fit dependence in stellar mass has a power-law index of $-0.6^{+0.9}_{-0.9}$, consistent with flat but inconsistent with a linear dependence at $1.8\sigma$. The best fit dependence on stellar metallicity has an index of $0.4^{+0.4}_{-0.4}$, consistent with flat at $1.1\sigma$ and also with linear at $1.3\sigma$, but inconsistent with a quadratic dependence at $3.5\sigma$.

\begin{figure*}
\centering
\includegraphics[width=\textwidth]{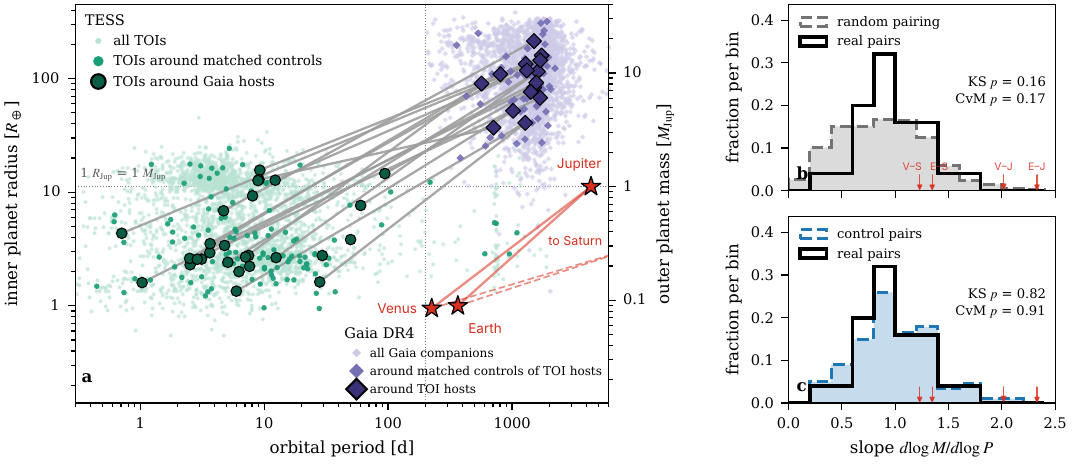}
\caption{Architectures of the inner-outer pairs. Panel a shows the same size-period diagram of Fig.~\ref{fig:planes}, but with lines joining the inner (TOI) and outer (\gaia) planet of each of the 25 pairs. Lines for the solar system planets Venus, Earth and Jupiter, Saturn are also drawn. 
Panels b and c show the histograms of the slope distribution, defined as $d\log M/d\log P$, of these pairs (black). Radii are converted to masses with the relation of \citet{2017ApJ...834...17C}, see text. Panel b also shows the slope distribution of random pairings of eligible TOIs and \gaia\ companions, which is slightly wider than the real slope distribution. Panel c shows the slope distribution of the control pairs, which is equally narrow as the observed pairs. Both panels indicate the Kolmogorov--Smirnov (KS) and Cram\'er--von Mises (CvM) $p$-values. Red arrows in b and c mark the slopes of these solar system pairs (Venus, Earth and Jupiter, Saturn). \label{fig:slopes}}
\end{figure*}

\subsection{No significant mass or period correlation} \label{sec:res_slope}
Planet formation and population synthesis models predict that the properties of inner and outer planets can be correlated, for example in mass or orbital period, depending on the formation mechanism \citep[e.g.][]{2021A&A...656A..71S,2021ApJ...920L...1M}. Indications for such correlations have also been identified in radial velocity surveys \citep[e.g.][]{2022ApJS..262....1R,2024ApJ...968L..25B,2025ApJ...988..101L}.
We test for these possible relations between the 25 pairs of a TOI with $P<200$\,d and the \gaia\ companion of its host (20 systems) using rank correlations of planet size (TOI radius against \gaia\ mass) and of orbital period. As a null hypothesis we use random pairings of the eligible planets.
We find no significant correlation in either size (Spearman $\rho=+0.14$, $p=0.58$ against random pairings) or period ($\rho=-0.38$, $p=0.08$). 

A visual inspection nevertheless shows that the lines joining the inner and outer planet are aligned (Fig.~\ref{fig:slopes}a). Such alignment would be expected if the masses of both planets are set by the initial disk surface density \citep[e.g.][]{2022ApJ...926...62C}. We test this by measuring the slope $d\log M/d\log P$ of each pair, converting planet radii using the mass-radius relation of \citet{2017ApJ...834...17C}, as \citet{2026arXiv261215481L}, and assigning giants ($R\geq10\,R_\oplus$) masses rising from 74 to 1000\,$M_\oplus$ at 20\,$R_\oplus$. The slope distribution is shown in the right panels of Figure~\ref{fig:slopes}. For reference, the Venus and Earth paired with Jupiter and Saturn have slopes of 1.2--2.3, so at the high end of or above the observed exoplanet pairs (0.4--1.7), but the solar system planets probe different period and mass ranges and are thus not directly comparable (arrows in Fig.~\ref{fig:slopes}b,c).

The observed slope distribution appears somewhat narrower than a distribution where inner and outer planets are randomly paired (Fig.~\ref{fig:slopes}b), though the significance of this difference is low (KS $p=0.16$, Cram\'er--von Mises $p=0.17$). In controlled pairs (e.g. the inner planet is paired with an outer planet from a different star with similar properties, and vice versa), the slope distribution is consistent with the real pairs (KS $p=0.82$, CvM $p=0.91$; Fig.~\ref{fig:slopes}c). 

Thus, the hint of a narrow slope distribution arises from a shared bias against detecting smaller planets in \tess and \gaia, likely through stellar magnitude. Combined with a population of inner and outer planets that are 2--3 decades apart in period and planet mass, this compresses the slope distribution to a narrow range of values, while the intrinsic distribution is consistent with random pairing.

\section{Discussion and conclusions} \label{sec:discussion}
We crossmatched the \tess objects of interest with the \gaia\ DR4 astrometric planet candidates and compared the resulting planetary architectures with matched control samples to investigate the strength and shape of the inner-outer planet correlation. Our main results are:
\begin{itemize}
\item TOI hosts are about twice as likely to host a \gaia\ astrometric giant candidate as matched controls ($2.1^{+0.6}_{-0.6}$; $p=0.018$), and \gaia\ hosts are about twice as likely to host a TOI ($2.2^{+0.5}_{-0.5}$; $p=0.003$).
\item The enhancement persists when matching on stellar metallicity ([M/H]), and shows no significant dependence on stellar mass or metallicity. It is similar for confirmed (CP/KP) and unconfirmed TOIs (2.3 and 2.1). It is also present for the more reliable \gaia\ candidates (gold and reliable classes: $2.4^{+0.8}_{-0.8}$) and weaker but consistent for the less reliable ones ($1.4^{+1.0}_{-0.9}$).
\item The enhancement around brown-dwarf-mass ($13$--$80\,M_{\rm Jup}$) companions of 3.0$^{+3.1}_{-1.6}$ is consistent with that around planet-mass ($\leq13\,M_{\rm Jup}$) companions (ratio $1.0^{+0.9}_{-0.5}$) and not detected for stellar ($>80\,M_{\rm Jup}$) companions in the gold sample.
\item The cross-matched planets show no significant differences from the matched controls in the distributions of inner planet period and size, or of outer companion mass, period, semi-major axis and eccentricity. The only difference is the lack of inner giants with short ($<$8\,d) orbital periods.
\item Inner and outer planets are not correlated in size, period, or mass-period slope, and the pairs are consistent with being randomly drawn from the control sample.
\end{itemize}

While the correlation between inner small planets and outer giants is robustly detected as an enhancement of a factor 2, the general absence of dependencies on planet and stellar properties, some of which were reported in the literature, is surprising. There are three possible explanations. First, \gaia\ probes a different mass regime than radial velocity surveys, which could explain some differences, but the strength of the correlation is not very different. Likewise, the TOIs are mainly mini-Neptunes, with fewer super-Earth detections than \kepler. Second, many planets are still candidates. With more confirmations and fewer false positives, correlations might strengthen; we do not see this in the current reliability statistics, but given the small sample sizes a modest increase in more reliable planets could reveal tighter correlations. Third, the properties of inner and outer planets may simply be uncorrelated, with the enhancement arising from a shared property: only a fraction $f\approx0.5^{+0.1}_{-0.1}$ of stars forms planetary systems, which increases the chance of detecting both an inner and an outer planet without correlating their properties.

Such a scenario could arise from various mechanisms: half of all stars lose their protoplanetary disks within 3 million years \citep{2001ApJ...553L.153H}, leaving them no time to form (giant) planets; alternatively, disks may rapidly deplete their dust through radial drift \citep[e.g.][]{2012A&A...539A.148B}, leaving them without enough mass to form observable exoplanets \citep[e.g.][]{2018A&A...618L...3M,2021ApJ...920...66M}. Additionally, planetary systems could be destroyed or suppressed by the presence of binaries \citep{2021MNRAS.507.3593M} or other stars in the natal cluster environment \citep[e.g.][]{2022EPJP..137.1132W}.

While this scenario for the origin of the relation between inner and outer planets goes against the idea that it constrains models of planet formation, it should be taken seriously as a null hypothesis to be rejected by future studies, given that the alternative of correlated properties of inner and outer planet is repeatedly rejected in this work and in the literature.

\begin{acknowledgments}
G.D.M. acknowledges support from ANID Fondecyt Regular 1252141, from ANID Basal FB210003, and from the ``Programa de Inserci\'on Acad\'emica 2025 de la Vicerrector\'ia Acad\'emica y Prorrector\'ia de la Pontificia Universidad Cat\'olica de Chile''.
This paper includes data collected by the TESS mission. Funding for the TESS mission is provided by the NASA's Science Mission Directorate.
This work has made use of data from the European Space Agency (ESA) mission \gaia (\url{https://www.cosmos.esa.int/gaia}), processed by the \gaia Data Processing and Analysis Consortium (DPAC).
The results reported herein benefitted from collaborations and/or information exchange within NASA's Nexus for Exoplanet System Science (NExSS) research coordination network sponsored by NASA's Science Mission Directorate and project ``Alien Earths'' funded under Agreement No. 80NSSC21K0593.
GDM made use of Anthropic Claude Sonnett 5.5 for code development and in redacting the manuscript. All generated content was reviewed and edited by GDM, who takes responsibility for the content of the manuscript.
\end{acknowledgments}

\software{NumPy, Matplotlib, SciPy, Astropy, astroquery, pandas}

\bibliography{gaiatess}
\bibliographystyle{aasjournalv7.1}

\end{document}